\documentclass[letterpaper,twocolumn,10pt]{article}
\usepackage{usenix2019_v3}

\usepackage{tikz}
\usepackage{amsmath} \usepackage{float}
\usepackage{xspace}
\newcommand{\sys}{{FlashUVM}\xspace}

\usepackage{graphicx}
\usepackage{filecontents}
\usepackage{enumitem}
\usepackage{pifont}
\usepackage[linesnumbered,ruled,vlined]{algorithm2e}
\usepackage{booktabs}
\usepackage{listings}

\usepackage{makecell}
\usepackage{xcolor}
\usepackage{cleveref}
\crefname{section}{§}{§§}
\Crefname{section}{§}{§§}
\usepackage{bm}
\usepackage{array}
\usepackage{wrapfig}
\usepackage{balance}
\usepackage{multirow}
\usepackage{caption}
\usepackage{subcaption} 
\usepackage{threeparttable}
\usepackage{todonotes}
\usepackage{framed}
\usepackage{diagbox}
\usepackage{wrapfig}

\usepackage{listings}
\usepackage{xcolor}

\definecolor{codegray}{rgb}{0.5,0.5,0.5}
\definecolor{codepurple}{rgb}{0.58,0,0.82}
\definecolor{backcolour}{rgb}{0.95,0.95,0.95}

\usepackage{listings}
\usepackage{xcolor}

\lstdefinestyle{cpp}{
  language=C++,
  basicstyle=\ttfamily\footnotesize,
  keywordstyle=\color{blue}\bfseries,
  commentstyle=\color{gray}\itshape,
  stringstyle=\color{red},
  numbers=none,
  breaklines=true,
  keepspaces=true,
  columns=fullflexible,
  aboveskip=3pt,
  belowskip=3pt,
  showstringspaces=false,
  tabsize=2
}
\hypersetup{
    colorlinks=true,
    linkcolor=blue,
    citecolor=blue,
    urlcolor=blue
}

\definecolor{c1}{HTML}{bcbd4c}
\definecolor{c2}{HTML}{7e0f12}
\definecolor{c3}{HTML}{b71a3b}
\definecolor{c4}{HTML}{6a7045}
\definecolor{c5}{HTML}{313c33}
\definecolor{ocre}{RGB}{243,102,25}
\definecolor{mygray}{RGB}{243,243,244}

\usepackage{filecontents} \usepackage{pifont}

\graphicspath{{figures/}{../}}

\begin{document}

\date{}

\title{\normalfont\bfseries\fontsize{19}{22}\selectfont
FlashUVM: Rethinking Unified Virtual Memory \\ on CPU–GPU Superchips}
 
\newcommand{\FlashAuthor}[3]{%
  \begin{minipage}[t]{0.22\textwidth}
    \centering\normalfont
    \fontsize{11}{13}\selectfont #1\par
    \fontsize{9.5}{11.5}\selectfont #2\par
    #3\par
  \end{minipage}%
}
\author{%
  \FlashAuthor{Renjie Cai}{University of Macau}{Macao SAR, China}%
  \FlashAuthor{Yanying Lin}{Harvard University}{USA}%
  \FlashAuthor{ChengZhong Xu}{University of Macau}{Macao SAR, China}%
  \FlashAuthor{Shutian Luo}{University of Macau}{Macao SAR, China}%
}

\hypersetup{
  pdftitle={FlashUVM: Accelerating LLM Inference with Low-Overhead GPU Demand Paging},
  pdfauthor={Renjie Cai, Yanying Lin, ChengZhong Xu, Shutian Luo}
}

\maketitle

\begin{abstract}
Large language models (LLMs) increasingly exceed GPU memory capacity, making CPU-memory offloading an attractive approach for inference. Unified Virtual Memory (UVM) enables transparent data migration without explicit application-level memory management. However, traditional UVM fails to exploit the high-bandwidth NVLink-C2C interconnects of emerging CPU--GPU superchips due to two fundamental mismatches: excessive software overhead relative to data transfer time and insufficient migration parallelism to utilize the available bandwidth.

We present \sys, a UVM-based memory-management system that combines persistent pinned CPU-memory backing with transparent demand paging for efficient LLM inference on CPU--GPU superchips. The GPU-dominated, read-mostly nature of LLM inference enables \sys to trade inexpensive CPU memory capacity for reduced page-fault-handling latency. By preparing memory resources ahead of time, \sys shifts expensive memory-management operations from the fault-handling critical path to initialization, fundamentally simplifying demand paging. Furthermore, \sys exploits spatial locality to aggregate and pipeline migrations, and recurring page-fault patterns to anticipate future memory demands without application-level hints. Implemented on NVIDIA GH200, \sys delivers an average of 3.68$\times$ the steady-state interconnect bandwidth of existing UVM-based systems and reduces time per output token by 44.4\% on average across four MoE models compared with existing baselines while running inference engines.

\end{abstract}

\section{Introduction}
Large language models (LLMs) increasingly rely on CPU memory to extend GPU memory capacity~\cite{sheng2023flexgen,kaplan2020scaling, achiam2023gpt,touvron2023llama,vaswani2017attention}, particularly for mixture-of-experts (MoE) models with large expert-weight footprints~\cite{jiang2024mixtral,moe-infinity} and long-context inference with growing KV caches~\cite{kwon2023efficient,lee2024infinigen,liu2024cachegen,qin2025mooncake}. On conventional PCIe-based systems, limited CPU--GPU bandwidth makes frequent data transfers expensive. Consequently, existing offloading systems rely on application-managed data placement, prefetching, and computation scheduling to minimize or overlap transfers~\cite{sheng2023flexgen,song2024promoe,lee2024infinigen,directkv}, at the cost of increased implementation complexity and tight coupling with model execution.

Emerging CPU--GPU superchips, such as NVIDIA Grace Hopper (GH200), change this tradeoff. NVLink-C2C connects CPU memory and GPU HBM with approximately $7\times$ the bidirectional bandwidth of PCIe~5.0~$\times$16~\cite{GH200,Hopper_GPU_Architecture}, substantially reducing the cost of CPU--GPU data movement. This high-bandwidth interconnect also makes direct GPU access to host memory attractive. Like application-managed offloading, however, direct access can require application-specific optimizations for efficient execution. Existing direct-access systems~\cite{directkv,lin2026dak} modify kernels or adjust their scheduling to reduce repeated remote reads. Unified Virtual Memory (UVM) offers a transparent alternative by migrating pages into HBM on demand, allowing subsequent accesses to be served locally without changes to kernels or their scheduling~\cite{NVIDIAUVM,kim2020batch,allen2021depth,xu2026nixie}.

However, traditional UVM fails to fully benefit from the increased interconnect bandwidth. Our measurements show that UVM achieves an average of 80.1\% of explicit-copy bandwidth over PCIe 4.0 and 5.0, but less than 10\% over NVLink-C2C (detailed in~\cref{sec:background-speed-mismatch}). Despite the substantially faster interconnect, UVM captures a much smaller fraction of the available transfer bandwidth. This counterintuitive result exposes a growing mismatch between UVM's software-driven migration mechanisms and the capabilities of emerging CPU--GPU interconnects.

This mismatch stems from the software overhead of traditional UVM's migration mechanism. GPU page faults trigger CPU-driven fault handling, memory allocation, mapping, and synchronization, introducing substantial overhead in orchestrating data transfers~\cite{kim2020batch,allen2021depth,allen2024fine}. While these operations are less significant relative to slower PCIe transfers, their costs become increasingly pronounced as NVLink-C2C substantially reduces data-transfer time. Consequently, software memory management becomes a critical bottleneck.

LLM inference offers an opportunity to simplify this migration mechanism. Model execution is predominantly GPU-driven, with CPUs rarely accessing offloaded data during inference. Moreover, model weights remain immutable, while KV-cache entries are written during prefill and incrementally appended during decoding, leaving previously generated entries largely unchanged. These characteristics relax CPU--GPU coherence requirements, creating an opportunity to simplify UVM's memory-management mechanism.

Building on this opportunity, our key insight is to \textit{trade inexpensive CPU memory capacity for reduced page-fault-handling latency}. Rather than incrementally optimizing UVM's software-intensive fault-handling pipeline~\cite{lin2025forest,nazaraliyev2025dream,zheng2027safe}, we fundamentally simplify demand paging by shifting expensive memory preparation out of the fault-handling critical path. Specifically, we maintain persistent pinned CPU-memory backing with pre-established DMA mappings, eliminating recurring host-memory preparation and reducing runtime migration overhead. Unlike conventional pinned-memory offloading, which requires explicit management of data transfers and GPU residency~\cite{sheng2023flexgen,directkv}, our approach combines pinned-memory backing with UVM's transparent demand paging to preserve application-transparent GPU memory access.

However, reducing software overhead alone is insufficient to fully exploit NVLink-C2C. Although LLM kernels exhibit massive GPU parallelism, we observe that concurrent accesses to the same nonresident pages generate redundant fault records but relatively few distinct pages requiring migration. Consequently, the limited number of independent migrations per fault batch prevents UVM from fully utilizing the high-bandwidth interconnect~\cite{kim2020batch}.

We present \sys, a transparent memory-management system for efficient LLM inference on CPU--GPU superchips. \sys realizes our key insight through pinned-memory-backed demand paging, combining persistent CPU-memory backing with a preallocated HBM cache and reusable GPU page-table structures to minimize recurring memory-management overhead.

Beyond lightweight demand paging, \sys exploits the structured spatial and temporal locality of LLM inference to overcome limited migration parallelism. LLM transformer operations, such as MoE computation and attention, often access contiguous memory regions, exhibiting spatial locality. Meanwhile, the repeated execution of Transformer layers during autoregressive decoding produces recurring memory-access patterns across decoding steps. Accordingly, \sys introduces two complementary mechanisms. Fault-driven lookahead exploits spatial locality to expand migration batches and pipeline successive transfers. Fault-history prefetching learns recurring fault patterns to anticipate future noncontiguous memory demands. Together, these mechanisms reduce exposed GPU stalls and improve interconnect utilization without requiring application-level hints or kernel modifications.

On NVIDIA GH200, \sys delivers an average of 3.68$\times$ the steady-state interconnect bandwidth of existing UVM-based systems, reduces steady-state decode latency by 44.4\% on average (up to 8.31$\times$) compared with existing baselines, and achieves 85.2\%--175.0\% of the decode throughput of specialized single-class application-managed offloading systems while transparently offloading both KV caches and expert weights. We make the following contributions:
\begin{itemize}
    \item \textit{UVM performance characterization on CPU--GPU superchips.} We identify two fundamental mismatches that limit UVM performance on high-bandwidth CPU--GPU interconnects: excessive software orchestration overhead and insufficient migration parallelism.
    \item \textit{Transparent memory-management design for high-bandwidth interconnects.} We develop \sys, combining lightweight demand paging with spatial and temporal prefetching to approach application-managed offloading performance without application modifications.
\end{itemize}

\section{Background and Limitations of UVM}
\begin{figure}[tbp]
  \centering
  \includegraphics[width=\columnwidth]{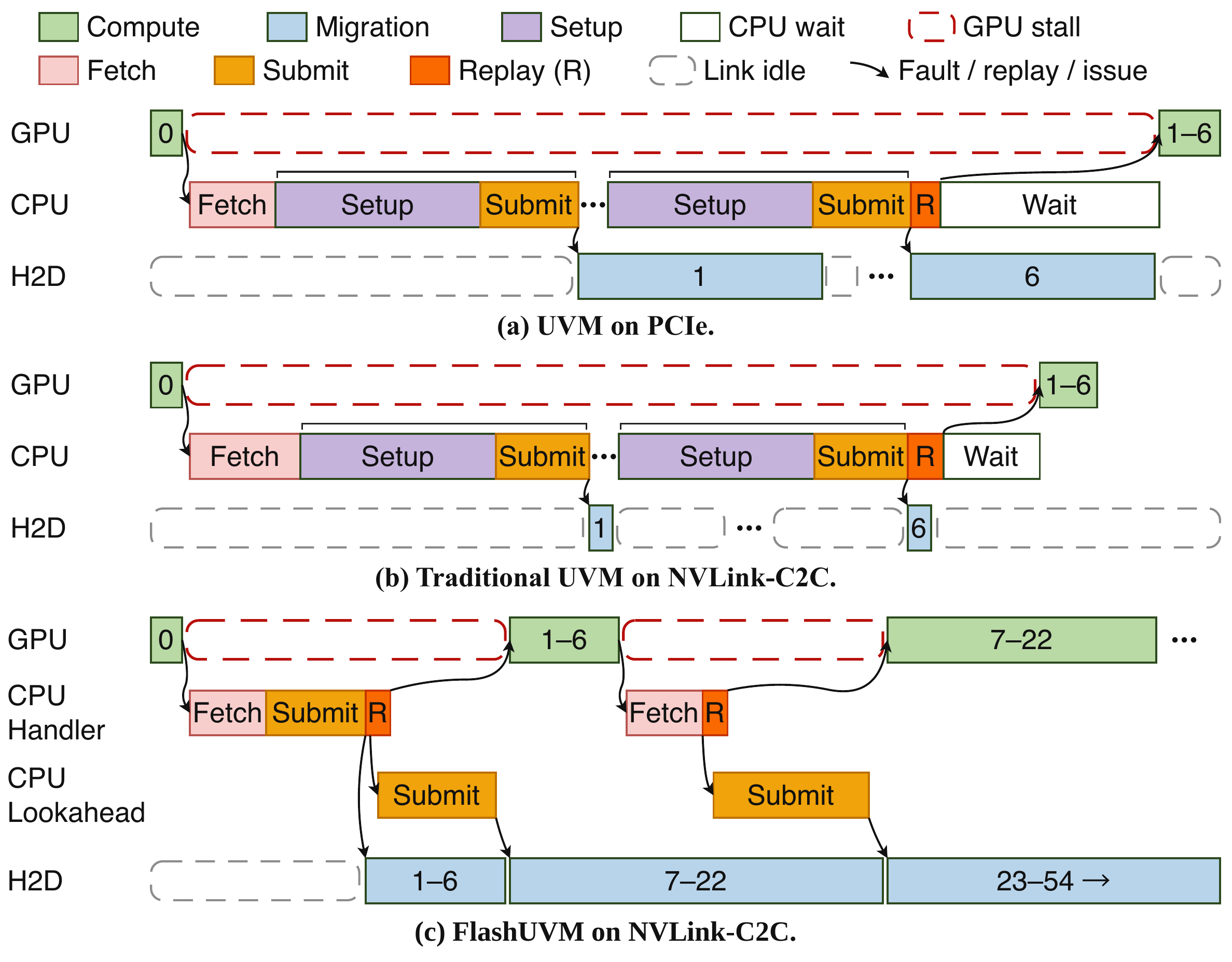}
  \caption{Fault-handling timelines of UVM.}
  \label{fig:intro-uvm-timeline}\label{fig:uvm-puvm-timeline-v63}
\end{figure}

\subsection{Abstraction and Effectiveness of UVM}
\label{sec:background-uvm}
UVM provides a convenient programming abstraction that allows applications to access data across CPU and GPU memory without explicitly managing data transfers. When a GPU accesses a non-resident page, the resulting page fault stalls the affected GPU execution and triggers a CPU-driven migration process. As illustrated in Fig.~\ref{fig:intro-uvm-timeline}(a), the UVM runtime retrieves fault information, prepares the necessary page mappings and migration descriptors, and submits data transfers to the host-to-device (H2D) engine. Once the requested pages are migrated and their mappings updated, the runtime replays the stalled GPU accesses.

\begin{figure}[tbp]
  \centering
  \includegraphics[width=0.95\columnwidth]{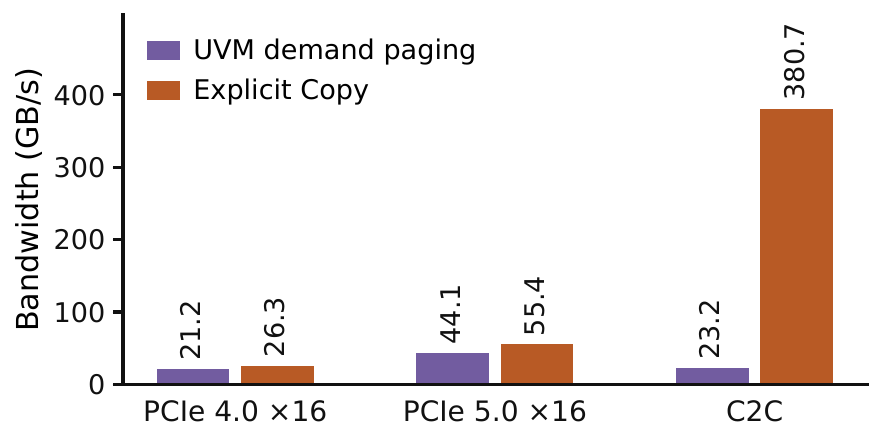}
  \caption{Bandwidth usage of default UVM demand paging and explicit copies across PCIe and C2C.}
  \label{fig:intro-uvm-kblocks-bw}
\end{figure}

Despite involving multiple rounds of CPU-side setup, transfer submission, and synchronization, this mechanism is reasonably effective on conventional PCIe-based systems. The relatively limited PCIe bandwidth makes data movement a major component of migration latency, partially masking software-side fault-handling overhead. As shown in Fig.~\ref{fig:intro-uvm-kblocks-bw}, traditional UVM achieves an average of 80.1\% of the bandwidth delivered by explicit PyTorch copies across PCIe 4.0 and 5.0. This relatively small performance gap demonstrates that UVM can provide transparent memory management with moderate overhead under PCIe bandwidth constraints.

\subsection{Software--Hardware Speed Mismatch}
\label{sec:background-speed-mismatch}
The emergence of CPU--GPU superchips fundamentally changes the balance between software orchestration and hardware data movement. NVLink-C2C substantially increases CPU--GPU interconnect bandwidth, reducing the time required to migrate data between host and device memory. However, traditional UVM retains its software-intensive, fault-driven migration workflow, including CPU-side fault processing, mapping management, transfer submission, and GPU replay~\cite{UnifiedandSystemMemory}.

As illustrated in Fig.~\ref{fig:intro-uvm-timeline}(b), faster data transfers expose software overhead that was previously partially masked by slower PCIe communication. Consequently, CPU-driven migration orchestration increasingly dominates fault-handling latency, leaving the high-bandwidth interconnect underutilized. As quantified in Fig.~\ref{fig:intro-uvm-kblocks-bw}, traditional UVM achieves less than 10\% of the bandwidth delivered by explicit PyTorch copies over NVLink-C2C, in sharp contrast to its 80.1\% efficiency on PCIe. While traditional UVM effectively hides explicit data management on PCIe-based systems, its software-intensive migration mechanism cannot keep pace with NVLink-C2C, creating a growing mismatch between software orchestration speed and hardware transfer capability.

\begin{figure}[tbp]
  \centering
  \includegraphics[width=\columnwidth]{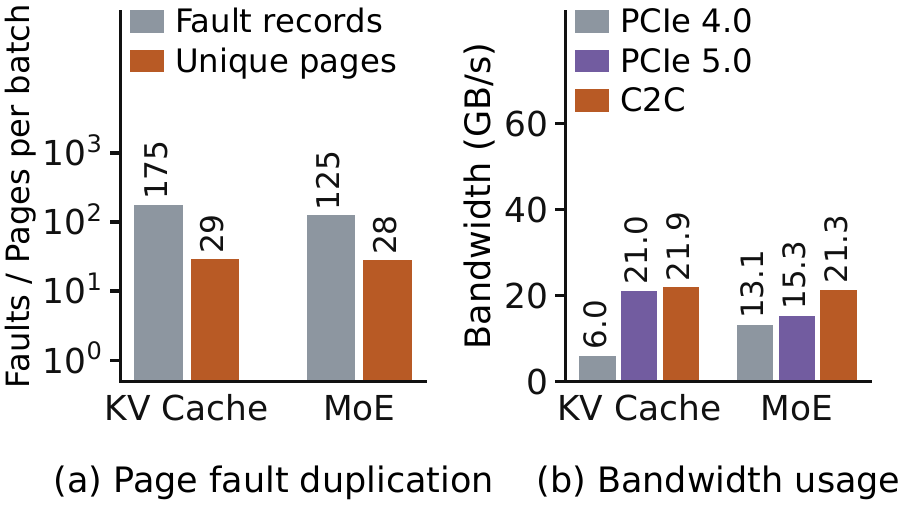}
  \caption{Runtime behavior of UVM demand paging for computation on KV cache and MoE kernel.}

  \label{fig:h800-uvm-batch-stages}
\end{figure}

\subsection{GPU--UVM Parallelism Mismatch}
\label{sec:GPU--UVM Parallelism Mismatch}
LLM inference kernels expose a fundamental mismatch between GPU execution parallelism and UVM migration parallelism. Attention and MoE GEMM exploit massive GPU parallelism by distributing computation across multiple streaming multiprocessors (SMs), yet these computations often access overlapping memory regions. In attention, thread blocks processing different queries or query heads may access the same KV-cache blocks. Similarly, in MoE GEMM, thread blocks processing different token tiles assigned to the same expert may reuse identical expert-weight tiles. Consequently, concurrent accesses from multiple SMs can generate numerous fault records for the same non-resident pages, even though each page needs to be migrated only once.

Traditional UVM coalesces redundant fault records to avoid unnecessary data transfers. However, this mechanism exposes a mismatch: high GPU execution parallelism does not necessarily translate into sufficient independent page migrations to saturate the interconnect. As shown in Fig.~\ref{fig:h800-uvm-batch-stages}(a), attention and MoE kernels generate 175 and 125 fault records per batch, respectively, but only 29 (16.6\%) and 28 (22.4\%) unique pages require migration, substantially reducing the effective migration batch size. Consequently, on NVLink-C2C, the achieved migration bandwidth is limited to 21.9\,GB/s for KV-cache accesses and 21.3\,GB/s for MoE kernels (Fig.~\ref{fig:h800-uvm-batch-stages}(b)), representing only 5.8\% and 5.6\% of the 380.7\,GB/s explicit-copy bandwidth. These results highlight that fault-driven migration cannot reliably translate the massive parallelism of LLM kernels into sufficient data movement to fully utilize high-bandwidth CPU--GPU interconnects.
\section{Opportunities and Motivation}

\subsection{Opportunities in LLM Inference}
Although traditional UVM provides general-purpose memory management across CPUs and GPUs, LLM inference exhibits several characteristics that create opportunities for a more efficient migration mechanism.

\begin{figure}[tbp]
  \centering
  \begin{subfigure}[b]{0.49\columnwidth}
    \centering
    \includegraphics[width=\linewidth]{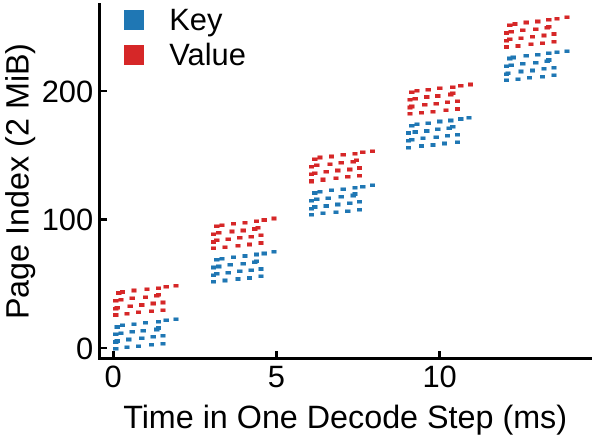}
    \caption{KV-cache accesses.}
    \label{fig:decode-kv}
  \end{subfigure}
  \hfill
  \begin{subfigure}[b]{0.49\columnwidth}
    \centering
    \includegraphics[width=\linewidth]{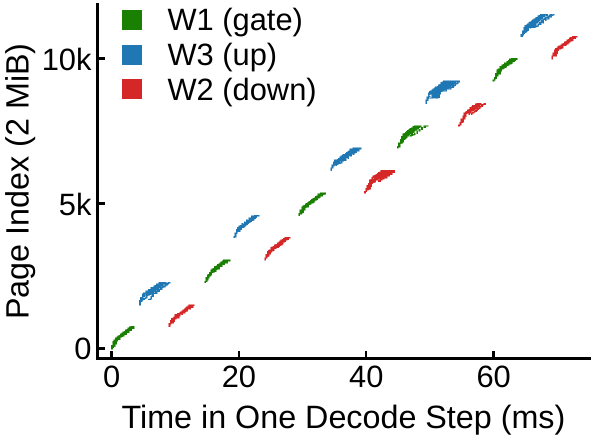}
    \caption{MoE expert-weight accesses.}
    \label{fig:decode-moe}
  \end{subfigure}
  \caption{Recurring 2\,MiB page accesses across  LLM decode steps, plotted by page index and time within each step.}
  \label{fig:decode-folded-moe-kv-layers14-23}
\end{figure}

GPU-dominated execution and distinct data-update patterns simplify memory management. LLM inference primarily executes on GPUs, with CPUs orchestrating execution without directly accessing offloaded data. MoE expert weights remain immutable throughout inference, whereas KV-cache entries are populated during prefill and incrementally appended during decoding, leaving previously written entries unchanged. Moreover, inference frameworks typically preallocate KV-cache storage, avoiding frequent memory allocation as sequences grow. These characteristics enable persistent CPU-memory backing and simplified GPU residency management, allowing clean blocks to be evicted without writeback while preserving modified KV-cache blocks.

LLM inference exhibits strong page-level spatial locality. We characterize page-level accesses for attention and MoE computation in Fig.~\ref{fig:decode-folded-moe-kv-layers14-23}, observing an average run length of more than five contiguous pages. Specifically, attention repeatedly accesses KV-cache blocks following sequential memory layouts, while MoE computation accesses contiguous expert-weight tiles reused across tokens routed to the same expert. Such spatial locality provides information beyond individual page faults, potentially enabling the memory manager to identify additional useful data transfers and sustain larger migration batches.

\textit{Recurring memory-access patterns.} Beyond spatial locality, the iterative and layer-by-layer execution of Transformer models creates opportunities to learn recurring memory-access patterns. During autoregressive decoding, the same model layers are repeatedly executed across successive tokens, potentially generating recurring sequences of accesses to model weights and KV-cache regions. Although UVM lacks application-level knowledge of model structures or tensor identities, these patterns may be inferred from observed GPU page faults and migration history. This creates an opportunity to predict future memory demands and adapt GPU memory residency without requiring application modifications or explicit framework hints.

These properties suggest that UVM can be specialized along two complementary dimensions: simplifying migration orchestration by exploiting relaxed memory-management requirements, and expanding migration parallelism by leveraging fault-derived access locality.

\begin{figure}[tbp]
  \centering
  \includegraphics[width=\columnwidth]{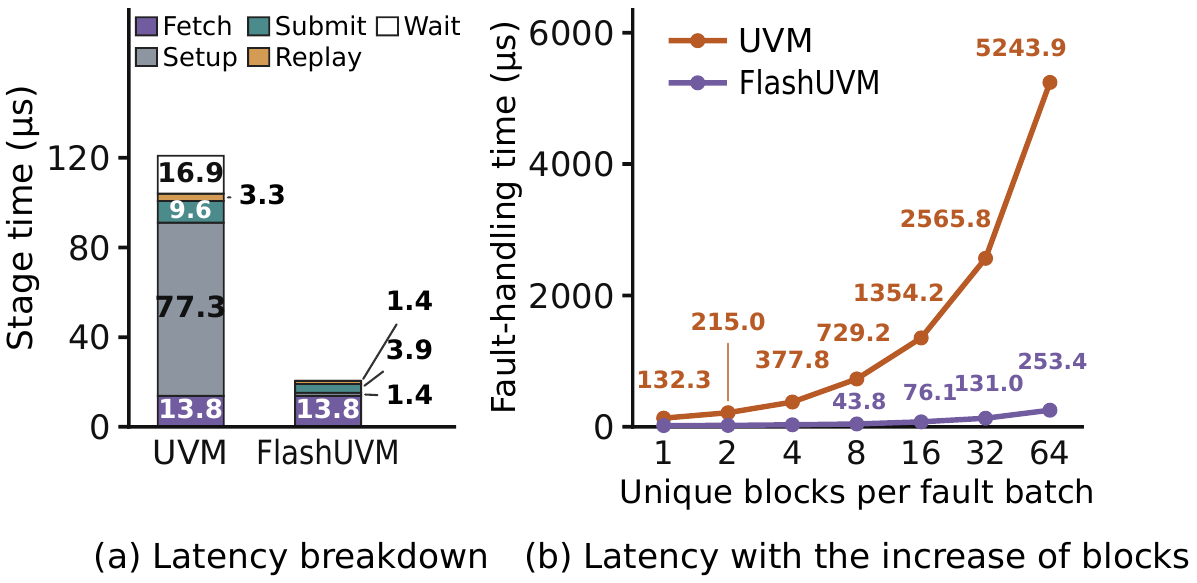}
  \caption{Page fault handling in default and pinned-memory-backed UVM.}
  \label{fig:orchestration-breakdown}
\end{figure} 


\subsection{Pinned-Memory-Backed Demand Paging}
\label{sec:motivation-streamlining}
The GPU-dominated execution and read-mostly data characteristics of LLM inference provide an opportunity to combine the lightweight memory management of pinned CPU memory with UVM's transparent demand paging. The key idea is to maintain a persistent pinned CPU-resident copy as the backing store while treating GPU memory as a bounded cache. This separation preserves fault-driven GPU memory access while avoiding repeated CPU-side mapping management and unnecessary writebacks for clean blocks. Preallocated HBM storage and preconstructed block-level mappings eliminate recurring allocation and mapping preparation, allowing multiple blocks to be migrated within a single software orchestration cycle. Together, these optimizations, as illustrated in Fig.~\ref{fig:intro-uvm-timeline}(b) and (c), eliminate repeated setup operations and amortize fault-handling overhead across multiple migrated blocks.

\begin{figure}[tbp]
  \centering
  \includegraphics[width=\columnwidth]{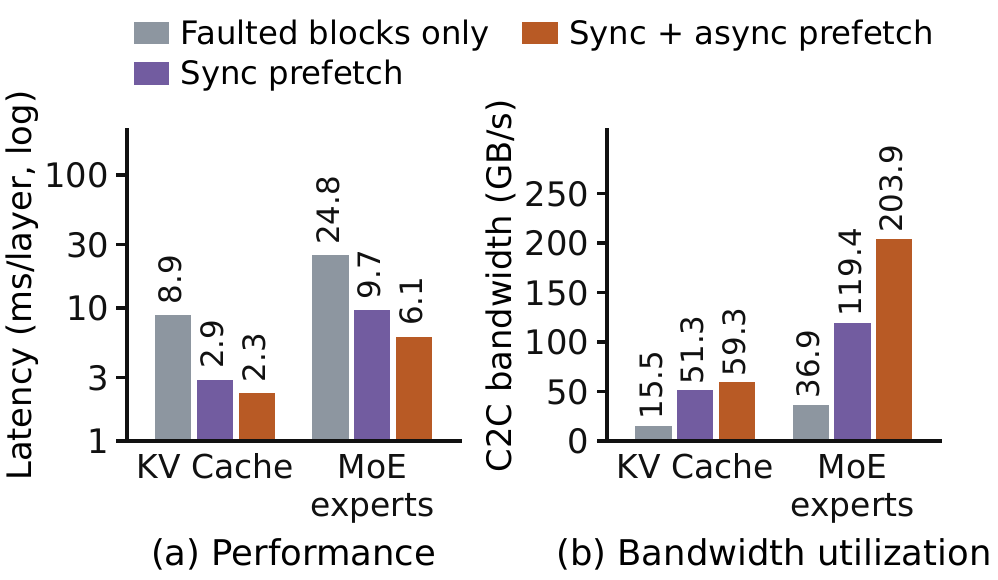}
  \caption{Comparison of different prefetching strategies.}
  \label{fig:puvm-prefetch-gh200}
\end{figure}

To assess how effectively this design removes the software bottleneck, we measure fault-handling latency and its sensitivity to migration batch size. As shown in Fig.~\ref{fig:orchestration-breakdown}(a), traditional UVM incurs 77.3~$\mu$s of setup overhead, 9.6~$\mu$s of submission overhead, and 16.9~$\mu$s of synchronous CPU waiting per single-block fault batch (120.9~$\mu$s total), whereas \sys reduces setup overhead to 1.4~$\mu$s, submission time to 3.9~$\mu$s, and CPU waiting to zero (20.5~$\mu$s total), lowering overall fault-handling latency by 5.9$\times$. Furthermore, as the number of unique blocks per fault batch increases from 1 to 64, \sys's speedup grows from 6.8$\times$ to 20.7$\times$, as shown in Fig.~\ref{fig:orchestration-breakdown}(b). While traditional UVM incurs recurring memory-management costs for additional blocks, \sys reuses its preallocated memory and mappings, allowing larger migration batches to amortize a relatively small software overhead.

\subsection{Fault-Driven Lookahead Migration}
\label{sec:motivation-parallelism}
The structured memory-access locality of LLM inference provides an opportunity to transform fragmented, fault-driven migrations into larger, pipelined transfers, mitigating the GPU--UVM parallelism mismatch. We achieve this through three complementary mechanisms: (1) batching distinct faulted pages to amortize migration overhead, (2) exploiting fault-derived locality to prefetch additional pages beyond immediate GPU requests, and (3) decoupling the submission of successive migration windows from their completion, allowing future transfers to be scheduled while earlier migrations remain in flight. As illustrated in Fig.~\ref{fig:intro-uvm-timeline}(c), \sys extends migration beyond the initially faulted blocks (1--6), proactively fetching blocks 7--22 through fault-driven readahead and initiating the subsequent window (blocks 23--54) through lookahead pipelining. Together, these mechanisms sustain H2D transfers across successive migration windows, improving NVLink-C2C utilization without requiring application-level prefetch hints or kernel modifications.

To quantify the benefits of these optimizations, we evaluate two representative LLM workloads: attention with KV-cache offloading and MoE computation with expert-weight offloading. As shown in Fig.~\ref{fig:puvm-prefetch-gh200}, adding synchronous and asynchronous lookahead prefetching to \sys reduces per-layer latency by 3.9$\times$ for 64K KV-cache attention (from 8.9 to 2.3~ms) and 4.1$\times$ for MoE experts (from 24.8 to 6.1~ms) compared with migrating faulted blocks only, while increasing effective NVLink-C2C bandwidth from 15.5 to 59.3~GB/s and from 36.9 to 203.9~GB/s, respectively. To further isolate the contributions to interconnect utilization, we incrementally enable the three migration optimizations. Batched migration increases effective bandwidth from 124.8 to 272.5~GB/s under concurrent page faults, while fault-driven readahead improves sequential migration bandwidth from 70.9 to 252.2~GB/s. Lookahead migration pipelining further increases sequential bandwidth to 324.4~GB/s. These results demonstrate that expanding migration opportunities and pipelining successive transfers can substantially improve NVLink-C2C utilization, complementing the reduced software overhead of pinned-memory-backed demand paging.

\begin{figure}[tbp]
  \centering
  \includegraphics[width=0.95\columnwidth]{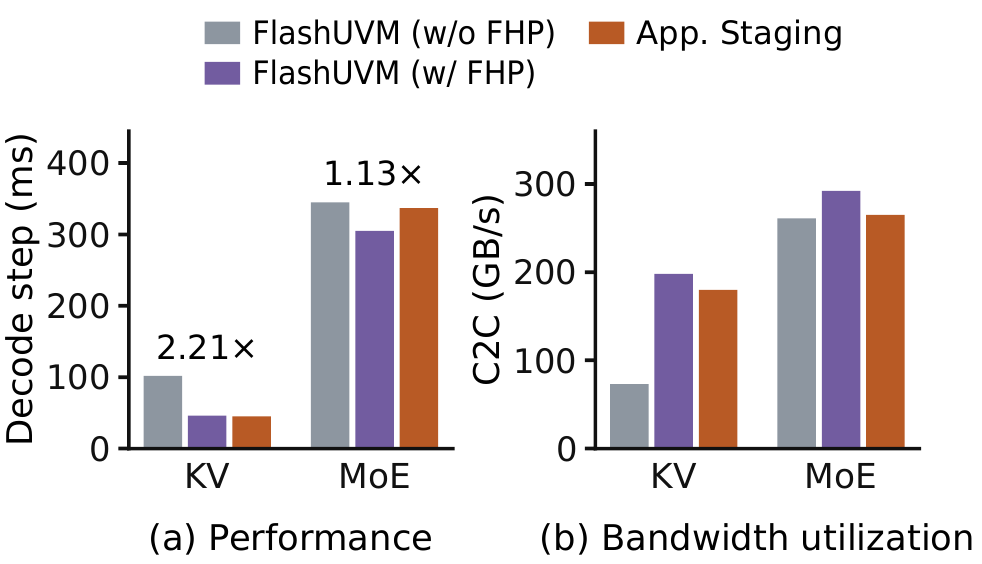}
  \caption{Benefits of fault-history prefetching (FHP) over pinned-memory-backed demand paging.}
  \label{fig:fhp-kv-moe-latency-c2c-gh200}
\end{figure}

\subsection{Exploiting Recurring Page-Fault Patterns}
\label{sec:motivation-recurring}
The iterative, layer-by-layer execution of Transformer models creates recurring memory-access patterns across decoding iterations. These patterns offer an opportunity to predict future migration demands directly from GPU fault and residency histories, without requiring model-specific information or application modifications. Unlike spatial readahead, which anticipates neighboring blocks, fault-history prefetching exploits temporal recurrence to predict noncontiguous memory accesses while preserving UVM transparency.

To assess this opportunity, we compare FHP against \sys without FHP and application-aware staging for KV-cache and MoE decoding, as shown in Fig.~\ref{fig:fhp-kv-moe-latency-c2c-gh200}. FHP reduces KV-cache decoding latency by 2.21$\times$ compared with \sys without FHP, benefiting from its highly recurring page-fault patterns. In contrast, MoE decoding achieves a more modest 1.13$\times$ improvement because its large per-step transfer volume makes execution largely interconnect-bandwidth-bound, leaving less exposed stall latency to hide. Notably, FHP approaches the performance of application-aware staging in both workloads and achieves comparable NVLink-C2C bandwidth utilization, despite relying solely on UVM-visible fault histories. These results demonstrate that recurring page-fault patterns can be exploited to improve transparent migration without application-level knowledge.

\providecommand{\cn}[1]{\ding{\the\numexpr 181+#1\relax}}

\section{System Overview}
\label{sec:design-overview}
\begin{figure}[tbp]
  \centering
  \includegraphics[width=0.99\columnwidth]{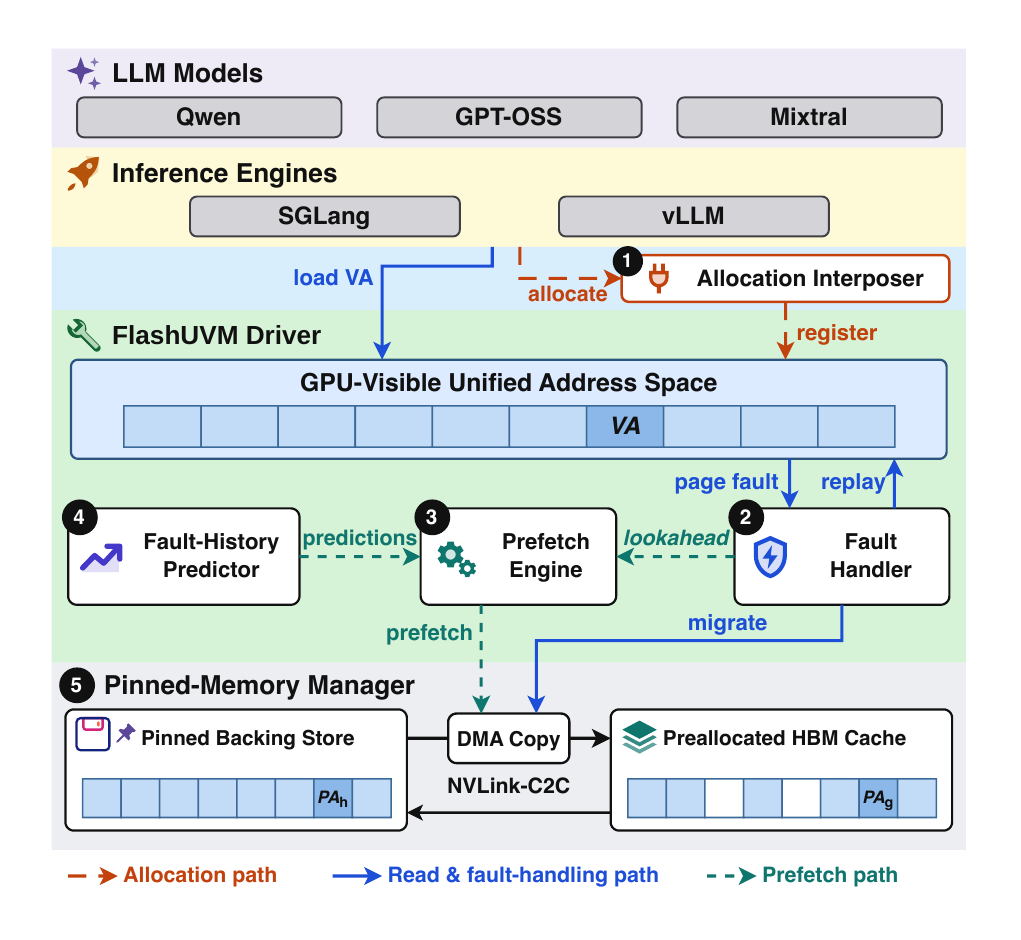}
  \caption{System architecture of \sys.} 
  \label{fig:puvm-system-architecture}
\end{figure}

\sys combines efficient data transfers from pinned CPU memory with UVM's transparent demand paging to exploit high-bandwidth CPU--GPU interconnects as shown in Fig.~\ref{fig:puvm-system-architecture}. \sys consists of five key components:

The \textit{Allocation Interposer} {\color[RGB]{0, 0, 0}{\ding{182}}} intercepts CUDA memory allocations from existing inference frameworks and registers selected buffers with \sys without requiring source-code modifications.

The \textit{Fault Handler} {\color[RGB]{0, 0, 0}{\ding{183}}} processes GPU page faults through the UVM replayable-fault mechanism. It coalesces concurrent faults, identifies distinct blocks requiring migration, updates access histories, and coordinates GPU fault replay.

The \textit{Prefetch Engine} {\color[RGB]{0, 0, 0}{\ding{184}}} executes speculative migrations asynchronously through a dedicated prefetch worker thread. It handles spatial readahead, lookahead pipelining, and history-guided prefetching without blocking GPU fault replay.

The \textit{Fault-History Predictor} {\color[RGB]{0, 0, 0}{\ding{185}}} learns recurring segment-level migration patterns from GPU fault histories. It predicts future migration demands and guides speculative prefetching without requiring application-level information.

The \textit{Pinned-Memory Manager} {\color[RGB]{0, 0, 0}{\ding{186}}} manages persistent pinned CPU-memory backing and a bounded, preallocated HBM cache. It records host DMA addresses and preconstructs GPU page-table structures at registration to avoid recurring HBM allocation, GPU page-table setup, and CPU mapping revocation on the fault path, while coordinating block residency and eviction.

\section{Low-Overhead Demand Paging}
\label{sec:low-overhead-demand-paging}
In this section, we study the mechanism of page fault handling and further optimize it by combining it with pinned CPU memory.

\subsection{Traditional UVM Page-Fault Handling}

\begin{figure}[t]
    \centering
    \begin{subfigure}{\linewidth}
        \centering
        \includegraphics[width=\linewidth]{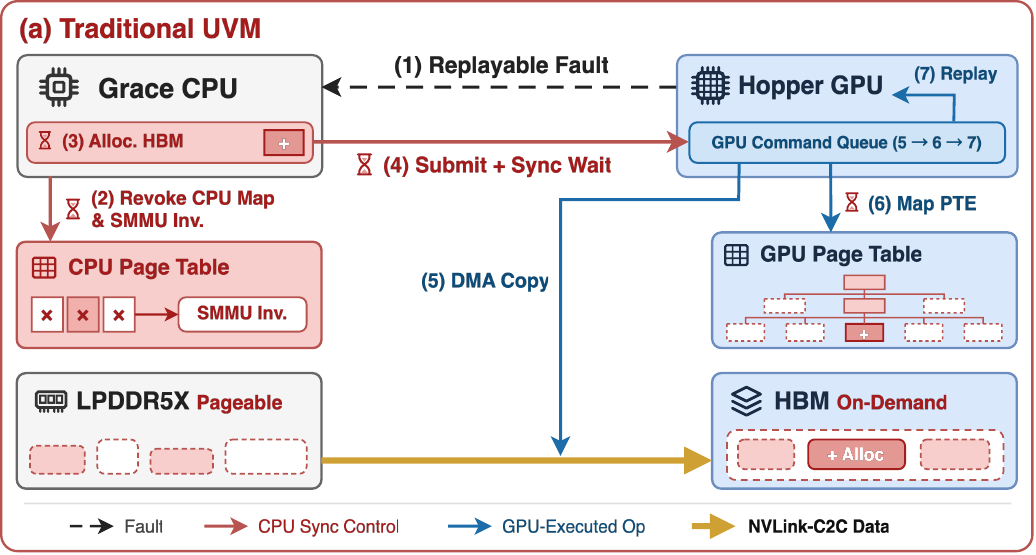}
        \caption{Traditional UVM.}
    \end{subfigure}
    \vspace{0.5em}
    \begin{subfigure}{\linewidth}
        \centering
        \includegraphics[width=\linewidth]{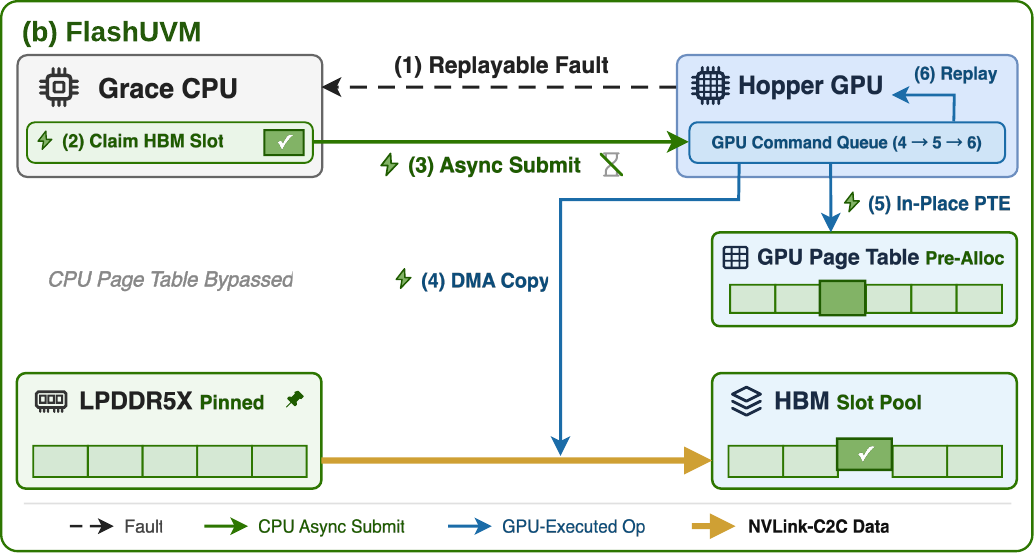}
        \caption{\sys.}
    \end{subfigure}
    \vspace{-1.5em}
    \caption{Comparison of page-fault handling on GH200.}
    \vspace{-.5em}
    \label{fig:uvm_fault_paths}
\end{figure}

Traditional UVM involves a series of memory-management
operations to service GPU page faults as illustrated in Fig.~\ref{fig:uvm_fault_paths}(a). When a GPU accesses a nonresident managed page, it generates a replayable page fault (Step~1). The UVM driver retrieves fault records from the GPU fault buffer, coalesces redundant faults, and determines the pages that require migration. To migrate CPU-resident pages to HBM, the driver revokes conflicting CPU mappings, which flushes the CPU TLBs and, through System Memory Management Unit (SMMU) invalidation callbacks, the device-side translations derived from those mappings (Step~2). It then allocates GPU physical memory (Step~3) and submits the commands to the GPU, waiting synchronously on the CPU for completion before servicing the next batch (Step~4). The GPU executes a host-to-device DMA copy over NVLink-C2C using the copy engine (Step~5). After migration, it updates the GPU page-table entries to establish the new residency mappings (Step~6) and executes fault replay (Step~7). These operations involve recurring memory preparation, mapping management, and synchronization, introducing substantial software overhead on the critical path relative to the short data-transfer latency on NVLink-C2C.

\subsection{Pinned-Memory-Backed Demand Paging}
\label{sec:design-paging-memory}

\sys simplifies traditional UVM page-fault handling by shifting recurring memory preparation off the critical path, as illustrated in Fig.~\ref{fig:uvm_fault_paths}(b). During initialization, \sys uses \texttt{libpuvm2} to intercept CUDA allocations from upper-layer runtimes, such as PyTorch, preallocating a bounded pool of 2\,MiB HBM slots via the driver and invoking \texttt{cudaHostAlloc} to allocate persistent pinned CPU memory backed by 64\,KiB host pages. During registration, the driver establishes and records DMA mappings for these backing pages and preconstructs 2\,MiB GPU page-table entries. When the GPU accesses a nonresident block, it triggers a replayable page fault (Step~1) same as traditional UVM. However, instead of allocating HBM on demand, the Fault Handler directly selects an available preallocated slot (Step~2) and asynchronously submits the commands to the GPU without CPU-side waiting on the critical path (Step~3). Unlike traditional UVM, \sys does not maintain CPU page-table mappings for the managed virtual address range; because the pinned memory remains a valid copy of every clean block, \sys never revokes CPU mappings or triggers SMMU invalidations on the fault path, and the GPU copies each block from its backing through the DMA addresses recorded once at registration (Step~4). Rather than constructing GPU page tables during fault handling, the GPU updates preconstructed page-table entries in place to establish HBM residency (Step~5). Finally, it executes fault replay to resume GPU execution (Step~6). Consequently, \sys eliminates recurring memory allocation and mapping preparation while preserving transparent demand paging.

\begin{algorithm}[!t]
\small
\DontPrintSemicolon
\KwIn{Fault batch $F$, preallocated HBM slot pool $\mathcal{S}$, preconstructed GPU PTE table $\mathcal{T}$, and free-slot reserve $R$.}

\textbf{CPU}: $B \gets \textit{CoalesceAndSort}(F)$\label{alg1:coalesce}\;

\tcc{\textcolor{blue}{Fast-Path Filtering Stage}}
\ForEach{block $b \in B$}{
    \uIf{$\textit{IsWriteUpgrade}(b)$\label{alg1:fastpath-start}}{
        \textbf{GPU}: $\textit{AsyncUpgradePTE}(\mathcal{T}[b])$ \tcp*[r]{mark dirty}
    }
    \uElseIf{$\textit{IsMapped}(b) \lor \textit{InFlight}(b)$}{
        \textbf{CPU}: $\textit{CoalesceReplay}(b)$\label{alg1:fastpath-end}\;
    }
    \Else{
        \textbf{CPU}: append $b$ to migration list $M$\;
    }
}

\tcc{\textcolor{blue}{Slot Allocation \& Eviction Stage}}
\ForEach{block $b \in M$\label{alg1:slot-start}}{
    \uIf{$\textit{FreeSlots}(\mathcal{S}) > 0$}{
        \textbf{CPU}: $s_b \gets \textit{AllocFreeSlot}(\mathcal{S})$\;
    }
    \Else{
        \textbf{CPU}: $(v, s_b) \gets \textit{SelectVictim}(\mathcal{S})$\;
        \textbf{GPU}: $\textit{AsyncInvalidate}(\mathcal{T}[v])$\;
        \lIf{$\textit{IsDirty}(v)$}{\textbf{GPU}: $\textit{AsyncWriteback}(v)$\label{alg1:evict-end}}
    }
}

\tcc{\textcolor{blue}{Pipelined Migration \& Mapping Stage}}
\ForEach{sub-batch $M_k \subseteq M$\label{alg1:pipe-start}}{
    \textbf{GPU}: $\textit{SemWait}(\textit{Deps}(M_k))$\;
    \ForEach{block $b \in M_k$}{
        \lIf{$\textit{IsZero}(b)$}{\textbf{GPU}: $\textit{AsyncZeroFill}(s_b)$\label{alg1:zerofill}}
        \lElse{\textbf{GPU}: $\textit{PreMappedDMA}(b, s_b)$\label{alg1:pipe-end}}
    }
}
\textbf{GPU}: $\textit{BatchUpdatePTE}(\mathcal{T}[M])$\label{alg1:map}\;

\tcc{\textcolor{blue}{Async Replay \& Reclamation Stage}}
\textbf{GPU}: $\textit{AsyncReplay}(B)$\label{alg1:replay}\;
\textbf{GPU}: $\textit{AsyncReclaim}(\mathcal{S}, R)$\label{alg1:reclaim} \tcp*[r]{off replay path}

\caption{Low-Overhead Demand Paging in \sys.}
\label{alg:fault-handler}
\end{algorithm}

\subsection{Lightweight Migration Orchestration}
\label{sec:lightweight-migration-orchestration}

\subsubsection{Efficient Demand-Fault Processing}
To minimize the overhead of servicing GPU page faults, the Fault Handler combines batched fault processing and lightweight handling of redundant faults, corresponding to the initial coalescing and \emph{Fast-Path Filtering} stage in Algorithm~\ref{alg:fault-handler}. Together, both strategies reduce fault-handling latency and exposed GPU stalls.

To improve page-fault processing efficiency, the Fault Handler batches faults targeting distinct 2\,MiB blocks, eliminating redundant fault-handling work while increasing migration concurrency. Specifically, the Fault Handler retains the strongest access permission for each block and processes up to 64 distinct blocks per batch. Selected blocks are sorted by address to facilitate locality tracking, while larger fault bursts are processed across consecutive batches with coalesced replay (Algorithm~\ref{alg:fault-handler}, Line~\ref{alg1:coalesce}).

To minimize unnecessary data migration, the Fault Handler introduces lightweight fault-handling paths that reuse existing transfers and mappings whenever possible. Specifically, it reuses in-flight migrations, upgrades write permissions in place, and directly replays faults whose mappings are already valid (Lines~\ref{alg1:fastpath-start}--\ref{alg1:fastpath-end}). For zero-initialized blocks, \sys directly clears HBM slots without transferring data from LPDDR (Line~\ref{alg1:zerofill}).

\subsubsection{GPU-Orchestrated HBM Slot Reuse}
\label{sec:design-slot-reuse}
To minimize HBM slot-reuse overhead, the Fault Handler coordinates victim eviction, incoming migration, and proactive reclamation through GPU-side hardware semaphores. This design preserves data correctness, overlaps independent transfers, and reduces CPU-side synchronization during demand paging.

When free HBM slots are available, the Fault Handler allocates them directly; otherwise, when an incoming block requires an occupied slot selected by the eviction policy, it first invalidates the victim's 2\,MiB GPU page-table entry and performs the required GPU TLB invalidation and memory barrier. Dirty victims are written back to their pinned LPDDR backing, while clean victims require no writeback (Lines~\ref{alg1:slot-start}--\ref{alg1:evict-end}). GPU hardware semaphores enforce the required ordering without CPU-side waiting on the common path.

Rather than waiting for all victim writebacks to finish, the Fault Handler pipelines incoming migrations with outstanding writebacks. Specifically, it groups incoming blocks into sub-batches of up to 16, each waiting only for writebacks involving its destination HBM slots or source LPDDR backing before issuing pre-mapped DMA transfers or zero-fills (Lines~\ref{alg1:pipe-start}--\ref{alg1:pipe-end}). This dependency-aware scheduling allows independent writebacks and migrations to overlap. Once the incoming blocks are migrated, the Fault Handler publishes their GPU mappings in a single batch and subsequently issues asynchronous fault replay (Lines~\ref{alg1:map}--\ref{alg1:replay}).

To further reduce the latency of subsequent fault batches, the Fault Handler proactively reclaims additional HBM slots after scheduling the current batch's mappings and replay (Line~\ref{alg1:reclaim}). It maintains a reserve of up to 32 slots, bounded by one thirty-second of the HBM cache capacity. These background reclamations are ordered after the current mapping updates but do not delay the current replay, allowing future migrations to reuse reclaimed slots once their dependencies are satisfied. Furthermore, previously written-back KV blocks are mapped writable upon reloading to avoid redundant write-upgrade faults during subsequent token appends.

\subsection{Maintaining Coherence During Host Access}
\sys maintains coherence by routing host accesses through the pinned backing store and synchronizing that store with HBM when needed. This protocol applies only to selected \texttt{cudaMalloc} buffers for model weights and KV caches. Their device pointers cannot be dereferenced by the CPU, so \sys can recycle HBM slots without revoking CPU mappings. Host-accessible allocations such as \texttt{cudaMallocManaged} retain standard UVM behavior.

When the framework copies data to the host, \sys first writes back any dirty HBM blocks in the requested range, then serves the read from the backing store. When the framework copies data to the device, \sys first waits for in-flight GPU work to finish. For a partial overwrite of a dirty block, it writes the block back to preserve the untouched bytes. It then invalidates the affected HBM copies and applies the host write to the backing store. The next GPU access reloads the updated data on demand.

\section{Locality-Aware Migration}
Despite the reduction in fault-handling overhead, reactive migration remains limited by the small number of distinct pages exposed by concurrent GPU page faults. To overcome this limitation, \sys exploits spatial locality through fault-driven lookahead in the Prefetch Engine and temporal locality through fault-history prefetching in the Fault-History Predictor. Together, these mechanisms anticipate future page demands, increase migration parallelism, and reduce GPU stalls without requiring application-level hints. Algorithm~\ref{alg:locality-prefetch} summarizes the overall locality-aware prefetching workflow .

\begin{algorithm}[!t]
\small
\DontPrintSemicolon
\KwIn{Address-sorted fault batch $B$, active scans $\mathcal{Q}$, transition graph $\mathcal{G}$, execution cursor $p$, lookahead windows $w_0, w_{\max}$, and lead budget $\Lambda$.}

\tcc{\textcolor{blue}{Pattern Learning Stage}}
\If{$\textit{LearningMode}$\label{alg2:learn-start}}{
    \textbf{Predictor}: $\textit{UpdateGraph}(\mathcal{G}, B)$\;
    \If{$\textit{IsStable}(\mathcal{G}) \lor \textit{Timeout}$}{
        \textbf{Predictor}: $\textit{Freeze}(\mathcal{G})$;\quad $\textit{LearningMode} \gets \text{false}$\;
    }
    \textbf{return}\label{alg2:learn-end}\;
}

\tcc{\textcolor{blue}{Spatial Lookahead \& Chasing Stage}}
\ForEach{fault $b \in B$}{
    \uIf{$\textit{IsClosed}(b)$\label{alg2:spatial-start}}{
        \textbf{Handler}: $q \gets \textit{MatchScan}(b, \mathcal{Q})$\;
        \If{$\textit{IsSequential}(q)$}{
            \textbf{Handler}: $w_q \gets w_0 \text{ (if new) else } \min(2w_q, w_{\max})$\;
            \textbf{Prefetcher}: $\textit{EnqueueWindow}(q, w_q)$\label{alg2:spatial-end}\;
        }
    }
    \ElseIf{$(q \gets \textit{NearFrontier}(b, \mathcal{Q})) \neq \emptyset$\label{alg2:chase-start}}{
        \textbf{Handler}: $w_q \gets \min(2w_q, w_{\max})$\;
        \textbf{Prefetcher}: $\textit{EnqueueWindow}(q, w_q)$\label{alg2:chase-end}\;
    }
}

\tcc{\textcolor{blue}{History-Guided Prefetching Stage}}
\ForEach{fault $b \in B$}{
    \uIf{$\textit{IsHistoryMarker}(b)$\label{alg2:marker-start}}{
        \textbf{Handler}: $\textit{MapOnly}(b)$\;
        \textbf{Predictor}: $p \gets \textit{AdvanceCursor}(p, b)$\label{alg2:marker-end}\;
    }
    \Else{
        \textbf{Predictor}: $p' \gets \textit{LocateCursor}(\mathcal{G}, p, b)$\label{alg2:pred-start}\;
        \If{$p' \neq p$}{
            \textbf{Predictor}: $p \gets p';\;\; \mathcal{P} \gets \textit{PredictSegments}(\mathcal{G}, p, \Lambda)$\;
            \textbf{Prefetcher}: $\textit{EnqueueWithMarkers}(\mathcal{P})$\;
        }
    }
}

\tcc{\textcolor{blue}{Async Migration \& Budget Control Stage}}
\textbf{Prefetcher}: $\textit{AsyncMigrateAndIdleWalk}(\mathcal{G}, \Lambda)$\label{alg2:async-migrate}\;
\textbf{Predictor}: $\Lambda \gets \textit{AdaptBudget}(\Lambda)$ \textit{(periodic)}\label{alg2:budget}\;

\caption{Locality-Aware Prefetching in \sys.}
\label{alg:locality-prefetch}
\end{algorithm}

\subsection{Fault-Driven Lookahead Migration}
\label{sec:page-fault-lookahead}
\label{sec:design-lookahead}

To expand migration parallelism across both KV caches and MoE
expert weights, \sys detects sequential memory accesses and
proactively migrates upcoming blocks in pipelined
\emph{lookahead windows} through the Prefetch Engine.

\subsubsection{Sequential Access Detection}

Because concurrent GPU warps often access multiple tensors
simultaneously, faults from different sequential scans can
arrive interleaved. To distinguish these scans, the Fault
Handler processes each fault batch in address order and
maintains up to eight concurrent \emph{candidate scans} per
registered region, recording the last faulted block address
of each scan.

Consecutive faults from a sequential scan are not necessarily
adjacent due to existing HBM residency, ongoing migrations,
and out-of-order warp accesses. Accordingly, \sys extends a
candidate scan if a fault hits the next block, skips at most
one block, or if all intervening blocks are already resident
or in flight (up to 64 blocks). Once sufficient matching
faults confirm sequential access, the Prefetch Engine queues
an initial lookahead window of four blocks, skipping resident
and in-flight blocks and respecting registered allocation
boundaries tracked by the Allocation Interposer
(Lines~\ref{alg2:spatial-start}--\ref{alg2:spatial-end}).

\subsubsection{Pipelined Lookahead Migration}

Issuing subsequent lookahead windows only after the GPU
exhausts prefetched blocks and faults again leaves stalls
between consecutive migration batches. To mitigate these
stalls, \sys pipelines successive windows through fault-driven
\emph{chasing}.

When a fault lands on an in-flight or newly mapped block
within $w$ blocks of the latest window's end
(\emph{frontier}), it signals that GPU execution is approaching
the prefetch frontier. The Fault Handler immediately queues
the next lookahead window on the Prefetch Engine
(Lines~\ref{alg2:chase-start}--\ref{alg2:chase-end}).
This allows successive migration batches to overlap in their
submission and execution, hiding fault-handling latency and
sustaining NVLink-C2C utilization.

\subsubsection{Adaptive Lookahead Window Sizing}

Lookahead window sizing involves a trade-off between
speculative migration overhead and migration parallelism.
Large windows may waste NVLink-C2C bandwidth and evict useful
HBM blocks when sequential scans terminate prematurely.
Conversely, small windows may leave the copy engine idle
before the Fault Handler queues subsequent migrations.

To balance this trade-off, \sys initializes the window with
four blocks and doubles its size upon each subsequent window
or chase, up to 32 blocks. This policy remains conservative
until sequential access is established, then rapidly expands
migration parallelism to hide fault-handling latency.
The upper bound limits speculative HBM consumption.

\subsection{Fault-History Prefetching}

While spatial lookahead exploits locality within contiguous
memory regions, it cannot anticipate noncontiguous accesses
across tensors and Transformer layers. Since autoregressive
decoding exhibits recurring cross-tensor access patterns,
\sys employs the Fault-History Predictor to learn these
patterns and proactively migrate upcoming blocks without
application-level hints.

\subsubsection{Learning Recurring Fault Patterns}

The Fault-History Predictor constructs a transition graph
from observed GPU page faults during a bounded learning
window. Each node represents a contiguous range of faulted
blocks (\emph{segment}), and each directed edge records
the transition between consecutively accessed segments.

During learning, \sys temporarily disables prefetching and
adopts FIFO eviction over evictable blocks, allowing offloaded
blocks to repeatedly fault and expose their recurring access
order. Once the graph stabilizes into a recurring cycle or
the learning timeout expires, the predictor freezes the
learned transitions for subsequent prediction
(Lines~\ref{alg2:learn-start}--\ref{alg2:learn-end}).

\subsubsection{Asynchronous Prediction and Synchronization}

During prediction, the Fault-History Predictor locates the
current segment using demand faults and follows learned
transitions to anticipate upcoming segments. The Prefetch
Engine asynchronously migrates their blocks into HBM.
Whenever the prefetch queue empties and unread prefetches
remain below the lead budget, the Prefetch Engine continues
traversing the graph to stay ahead of GPU execution
(Lines~\ref{alg2:pred-start}--\ref{alg2:async-migrate}).

However, successful prefetching suppresses subsequent page
faults, reducing the predictor's visibility into GPU execution
progress. To address this challenge, \sys introduces
\emph{history markers}: selected prefetched blocks are
migrated into HBM while their GPU page-table entries remain
intentionally unmapped. Accessing a marker triggers a
lightweight mapping-only fault without redundant data
migration, allowing the predictor to advance its execution
cursor and release protection on earlier prefetches
(Lines~\ref{alg2:marker-start}--\ref{alg2:marker-end}).

\subsubsection{Adaptive Prefetch Lead Control}

Aggressive prefetching may fill HBM with unread speculative
blocks and crowd out reusable data, whereas conservative
prefetching may expose migration latency.

To balance these competing demands, \sys maintains an
adaptive prefetch lead budget $\Lambda$ that bounds the
number of prefetched but unread blocks. The controller
periodically increases $\Lambda$ when prefetching falls
behind GPU execution and decreases it when speculative
blocks experience eviction pressure
(Line~\ref{alg2:budget}). This policy overlaps upcoming
migrations with GPU computation while preserving HBM
capacity for reusable blocks.

\begin{figure*}[tbp]
  \centering
  \begin{minipage}[t]{0.99\textwidth}
    \centering
    \includegraphics[width=\linewidth]{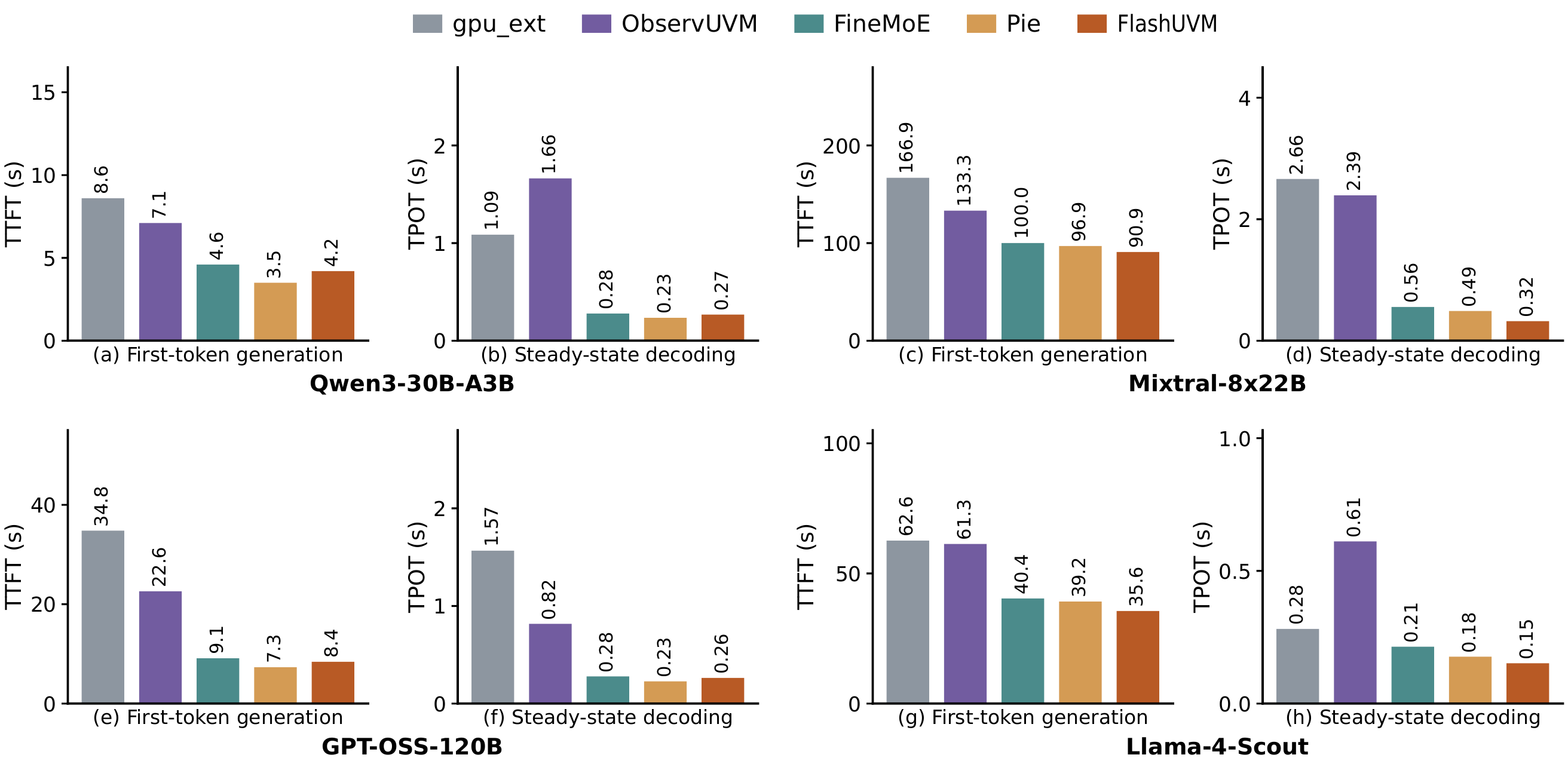}
  \end{minipage}\hfill

  \caption{Serving latency across four MoE models}

  \label{fig:eval-end-to-end-latency}
\end{figure*}

\section{Implementation}
\label{sec:impl}
We implement \sys on Linux AArch64 with 64\,KiB host pages by extending NVIDIA's open-source UVM driver (v580.105.08)~\cite{NVIDIAUVM,nvidia-open-uvm-580} and preloading a user-space library, \texttt{libpuvm2}, into vLLM~0.16~\cite{vLLM}. The driver and library comprise approximately 10,300 and 4,300 lines of C, respectively.

At allocation time, \texttt{libpuvm2} intercepts \texttt{cudaMalloc} calls and identifies dedicated KV-cache and MoE expert-weight buffers using allocation sizes and counts.  Unmatched allocations, including activations and CUDA Graph workspaces, follow the native allocation path and remain in HBM. The library places selected buffers in a single registered virtual arena with 256\,MiB gaps between buffers. These gaps stop spatial lookahead at tensor boundaries while allowing the fault-history predictor to learn transitions across tensors. For compatibility with JIT-compiled kernels, the library reports standard device-memory attributes for these buffers.

\section{Evaluation}
\label{sec:evaluation}
\subsection{Experimental Setup}
\label{sec:eval_setup}
\textbf{Hardware.}
We evaluate \sys on an NVIDIA GH200 Grace Hopper Superchip~\cite{GH200} equipped with 96\,GB of HBM3 and Grace LPDDR5X memory, interconnected via NVLink-C2C with up to 900\,GB/s aggregate bidirectional bandwidth.

\textbf{Workloads.}
All experiments run on vLLM~0.16~\cite{kwon2023efficient} under matched HBM budgets using ShareGPT~\cite{Sharegpt} prompts. For Qwen3-30B-A3B and GPT-OSS-120B, each system serves 128 foreground requests; for Mixtral-8x22B and Llama-4-Scout, 16 requests arrive following a Poisson process.

\textbf{Baselines.} We compare \sys against four state-of-the-art memory-offloading systems:

\begin{itemize}\itemsep0pt
\item \textbf{ObservUVM}~\cite{pratheek2026observability}: Optimizes GPU memory oversubscription through UVM driver-level memory management.
\item \textbf{gpu\_ext}~\cite{zheng2027safe}: Extends GPU memory capacity through transparent UVM-based paging and migration.
\item \textbf{FineMoE}~\cite{yu2026taming}: Optimizes MoE expert offloading through application-managed expert placement and migration.
\item \textbf{Pie}~\cite{xu2024pie}: Optimizes KV-cache offloading through application-level memory management and data transfers.
\end{itemize}

\textbf{Models.} We evaluate four MoE models: Qwen3-30B-A3B (BF16)~\cite{yang2025qwen3}, GPT-OSS-120B (MXFP4)~\cite{openai2025gptoss}, Mixtral-8x22B (Q8\_1 GGUF)~\cite{jiang2024mixtral}, and Llama-4-Scout (Q8\_K GGUF)~\cite{Llama-4-Scout}, covering diverse model sizes, precisions, quantization formats, and expert-weight footprints.

\textbf{Performance Metrics.}
We primarily measure steady-state TPOT over a common decode window, aligning output-token intervals across systems and weighting requests equally. We also report TTFT, measured from request submission to first-token emission, to evaluate initial response latency.

\subsection{End-to-End Performance}
\label{sec:eval-comparison}

\subsubsection{Serving Latency}
We evaluate whether \sys{} can reduce the serving latency of transparent memory offloading and achieve performance comparable to application-managed offloading systems. As shown in Fig.~\ref{fig:eval-end-to-end-latency}, \sys{} reduces TPOT by an average of 44.4\% and TTFT by 25.7\% compared with existing baselines across all four models, while consistently outperforming both UVM-based baselines (ObservUVM and gpu\_ext). These improvements stem from simplifying the migration critical path and expanding effective migration parallelism, thereby reducing memory migration stalls during inference. On Mixtral-8x22B (90.9\,s vs.\ 133.3--166.9\,s) and Llama-4-Scout (35.6\,s vs.\ 61.3--62.6\,s), \sys{} also substantially reduces TTFT relative to both UVM baselines, alongside Qwen3-30B-A3B and GPT-OSS-120B.

Compared with application-managed offloading systems, \sys{} consistently outperforms FineMoE, reducing TPOT by an average of 20.5\% (3.6\%--7.1\% lower on Qwen3-30B-A3B and GPT-OSS-120B, and 28.6\%--42.9\% lower on Llama-4-Scout and Mixtral-8x22B), despite offloading both expert weights and KV caches rather than only expert weights. Compared with Pie, which retains all expert weights in HBM, \sys{} incurs 13.0\%--17.4\% higher TPOT on Qwen3-30B-A3B and GPT-OSS-120B due to additional expert migration, but achieves 16.7\%--34.7\% lower TPOT on Llama-4-Scout and Mixtral-8x22B, reducing TPOT by 5.2\% on average overall. These results demonstrate that \sys{} substantially narrows the performance gap between transparent memory management and application-managed offloading, without requiring application-specific data placement, prefetching, or inference engine modifications.

\subsubsection{Interconnection Bandwidth Usage}
\begin{figure}[tbp]
  \centering
  \begin{minipage}[t]{0.49\textwidth}
    \centering
    \includegraphics[width=\linewidth]{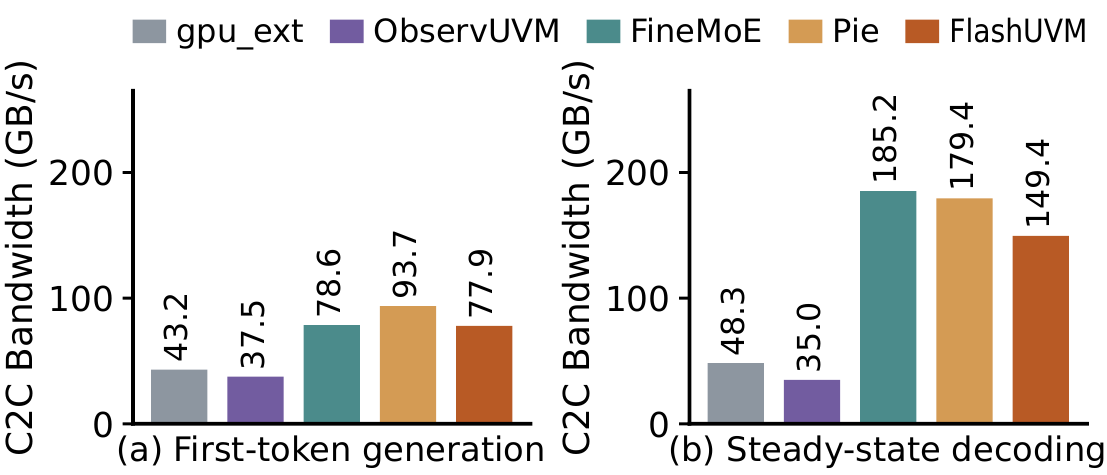}
  \end{minipage}

  \caption{NVLink-C2C bandwidth usage.}

  \label{fig:eval-link-bandwidth}\label{fig:eval-baselines-q3-c2c}\label{fig:eval-quantized-bandwidth}
\end{figure}

We evaluate how effectively \sys{} exploits the high bandwidth of NVLink-C2C to accelerate memory migration. As shown in Fig.~\ref{fig:eval-link-bandwidth}, \sys{} sustains an average interconnect bandwidth of 149.4\,GB/s during steady-state decoding, compared with 35.0\,GB/s for ObservUVM and 48.3\,GB/s for gpu\_ext. Despite the high bandwidth available on NVLink-C2C, existing UVM-based systems remain constrained by software overhead along the migration critical path and limited effective migration parallelism. By removing recurring setup overhead from the critical path and pipelining migrations ahead of demand, \sys{} achieves $4.27\times$ and $3.09\times$ the average interconnect bandwidth of ObservUVM and gpu\_ext, respectively ($3.68\times$ on average). These results explain the substantial serving latency reductions achieved by \sys{} over existing UVM-based 
systems.

\subsubsection{Memory Usage}
\begin{figure}[tbp]
  \centering
  \begin{minipage}[t]{0.45\textwidth}
    \centering
    \includegraphics[width=\linewidth]{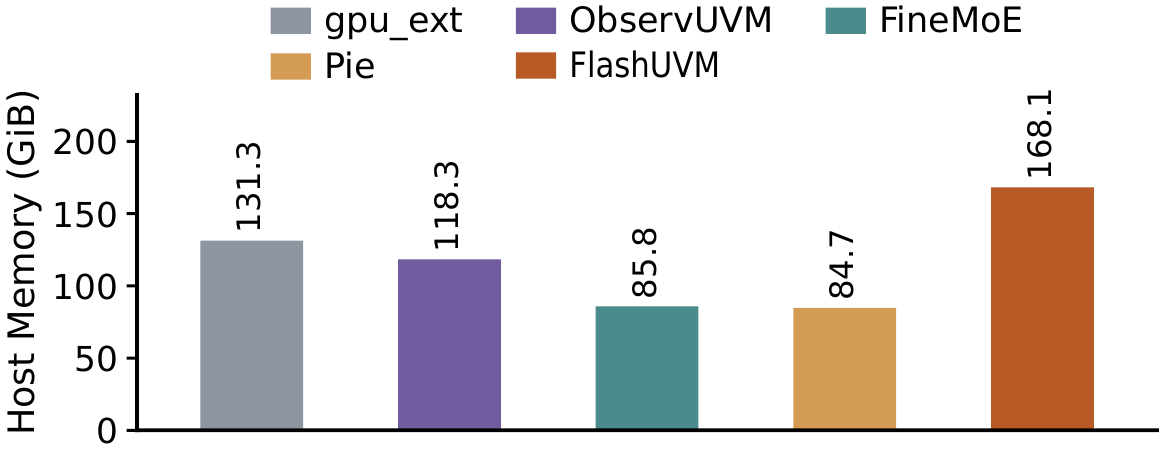}
  \end{minipage}\hfill

  \caption{CPU memory usage across four MoE models.}

  \label{fig:eval-lpddr}\label{fig:eval-quantized-lpddr}
\end{figure}

Since all evaluated systems maximize HBM utilization, we
primarily compare their CPU memory consumption, as shown
in Fig.~\ref{fig:eval-lpddr}. \sys{} consumes an average of 36.8\,GiB more CPU memory than gpu\_ext across the four models. Because traditional UVM (and gpu\_ext) already retains CPU pages after migrating them to the GPU, almost all of this overhead in our prototype comes from pinning the 256\,MiB arena padding holes inserted between offloaded tensors (e.g., 143 holes totaling 35.75\,GiB out of the 36.5\,GiB difference on Qwen3-30B-A3B); leaving these holes unpinned would eliminate most of this overhead. Even with pinned padding, \sys{} achieves an average of $5.06\times$ decode speedup over gpu\_ext while comfortably fitting within the abundant Grace LPDDR5X capacity on GH200.

\subsection{Component-Level Evaluation}
\label{sec:eval-portability}

We evaluate each mechanism independently on default UVM, ObservUVM, and gpu\_ext. Application-managed offloading systems (Pie and FineMoE) are excluded because they bypass the demand-paging path targeted by our mechanisms.

\begin{figure}[tbp]
  \centering
  \includegraphics[width=\columnwidth]{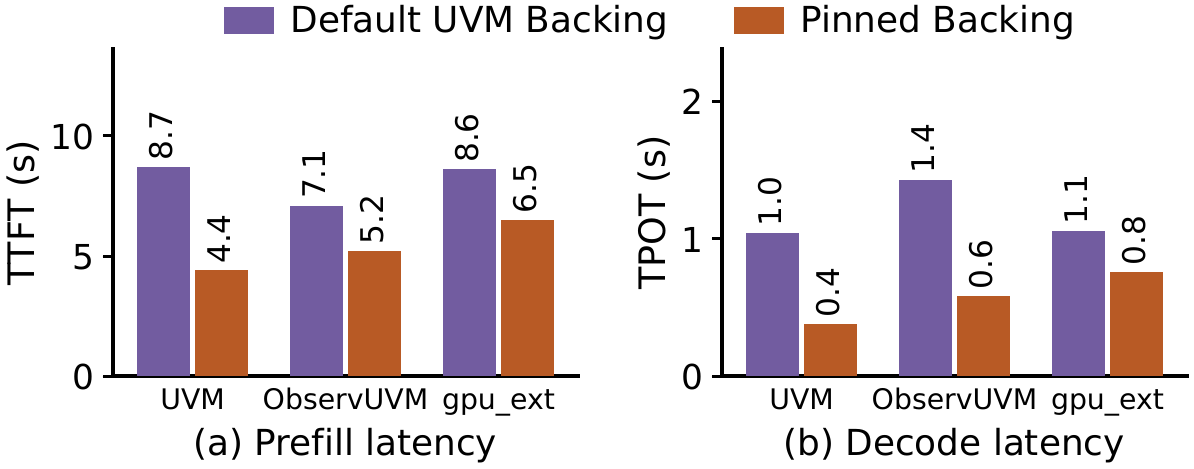}
  \caption{Impact of pinned-memory-backed demand paging on LLM inference latency.}

  \label{fig:eval-pinned-paging}
\end{figure}

\subsubsection{Benefit of Pinned-Memory-Backed Paging}
We evaluate the effectiveness of pinned-memory-backed demand 
paging in reducing memory migration overhead compared with 
conventional demand paging.
As shown in Fig.~\ref{fig:eval-pinned-paging}, this optimization 
reduces TPOT by 60.0\%, 57.1\%, and 27.3\% on default UVM, ObservUVM, 
and gpu\_ext, respectively.
By maintaining persistent backing copies in pinned CPU memory, 
this mechanism eliminates recurring memory allocation and mapping 
overhead and avoids unnecessary writebacks of clean pages.
These results demonstrate that simplifying the demand-paging 
critical path substantially improves serving performance 
across different UVM-based drivers.

\subsubsection{Advantage of Fault-Driven Lookahead Migration}
\label{sec:eval-lookahead}
\begin{figure}[tbp]
  \centering
  \includegraphics[width=\columnwidth]{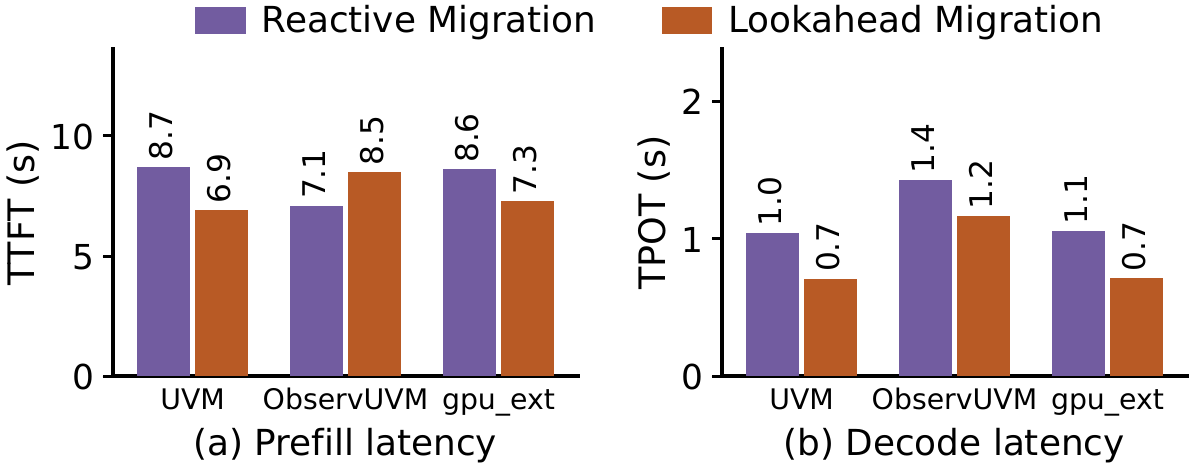}
  \caption{Impact of fault-driven lookahead migration.}
  
  \label{fig:eval-lookahead}
\end{figure}

We evaluate the effectiveness of fault-driven lookahead migration in improving interconnect utilization and reducing decoding latency. As shown in Fig.~\ref{fig:eval-lookahead}(b), this optimization reduces TPOT by 30.0\%, 14.3\%, and 36.4\% on default UVM, ObservUVM, and gpu\_ext, respectively. By detecting contiguous forward access patterns and asynchronously migrating subsequent windows ahead of demand, this mechanism increases effective migration parallelism without modifying the underlying demand-paging path. During prefill (Fig.~\ref{fig:eval-lookahead}(a)), lookahead reduces TTFT on default UVM (8.7 to 6.9\,s) and gpu\_ext (8.6 to 7.3\,s), whereas ObservUVM's TTFT increases from 7.1 to 8.5\,s because speculative prefetching causes ObservUVM's eviction policy to displace pages before reuse. Overall, these results demonstrate that exploiting spatial locality in page-fault patterns substantially improves decoding performance across different UVM-based drivers.

\subsubsection{Benefit of Fault-History Prefetching}
\label{sec:eval-fhp}
\begin{figure}[tbp]
  \centering
  \includegraphics[width=0.95\columnwidth]{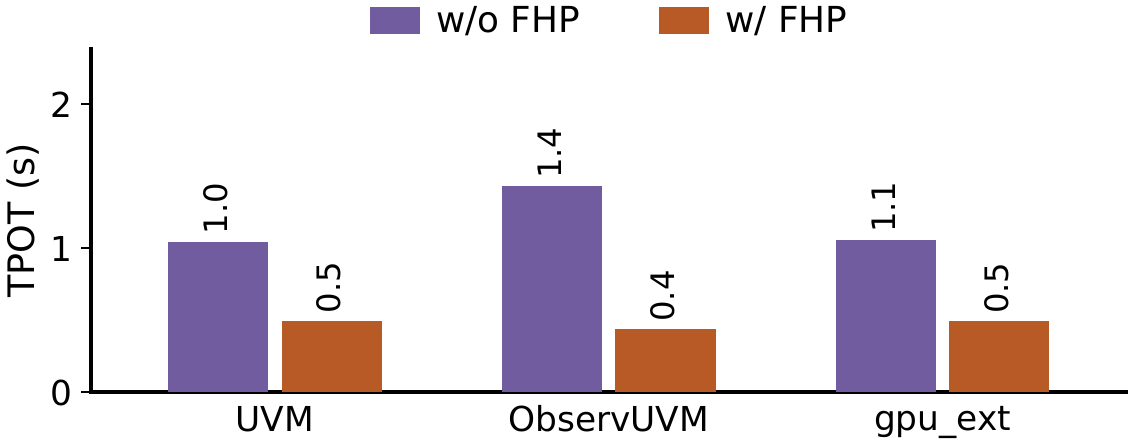}
  \caption{Benefit of fault-history prefetching (FHP) on decoding latency.}
  
  \label{fig:eval-fhp}
\end{figure}

We evaluate the effectiveness of fault-history prefetching (FHP) in reducing demand-paging stalls. As shown in Fig.~\ref{fig:eval-fhp}, FHP reduces TPOT by 50.0\%, 71.4\%, and 54.5\% on default UVM, ObservUVM, and gpu\_ext, respectively (after learning for 145\,s, 249\,s, and 189\,s), achieving the largest individual performance gains on ObservUVM and gpu\_ext. By learning recurring fault sequences, FHP identifies future migration demands across noncontiguous virtual addresses and initiates migrations ahead of demand. These results demonstrate that exploiting recurring page-fault patterns substantially reduces demand-paging stalls across different UVM-based drivers.

\section{Related Work}

\textbf{GPU UVM system}. Prior work has characterized the performance limitations of GPU UVM, including page-fault handling, migration overhead, and memory oversubscription~\cite{jones2025helm,jung2023deepum,ausavarungnirun2017mosaic}. Other studies improve GPU memory management through adaptive migration and eviction policies~\cite{li2019framework,ganguly2019interplay}. DREAM~\cite{nazaraliyev2025dream} explores device-driven virtual-memory management to reduce CPU involvement, while gpu\_ext~\cite{zheng2027safe} enables programmable GPU memory-management policies through eBPF. In contrast, by combining persistent pinned-memory backing with preallocated HBM storage and reusable mappings, \sys preserves transparent demand paging while reducing migration-management costs.

\textbf{Memory Migration and Prefetching}. Prior systems improve UVM performance by exploiting memory-access locality and coordinating data migration. DeepUM~\cite{jung2023deepum} exploits tensor information and correlation-based page prefetching, while G10~\cite{zhang2023g10} schedules tensor migrations using model-derived information. SUV~\cite{pratheek2024suv} uses static analysis to guide UVM management, whereas Forest~\cite{lin2025forest} develops access-aware UVM policies. Prior work has examined interactions between prefetching and page eviction~\cite{ganguly2019interplay}. Unlike these approaches, \sys combines fault-driven spatial lookahead with lightweight history-based prediction to anticipate migration demands on high-bandwidth CPU--GPU systems without requiring application-level hints.

\textbf{LLM Memory Offloading}. Existing LLM inference systems extend GPU memory capacity through application-managed offloading and caching~\cite{xu2024pie,directkv,lin2026dak,yu2026superinfer,gao2024cost,moe-infinity,song2024promoe,yu2026taming,eliseev2023fast,qin2025mooncake,wang2026achieving}. KTransformers~\cite{chen2025ktransformers} combines CPU and GPU computation for MoE inference, while FineMoE~\cite{yu2026taming} performs fine-grained expert offloading. InfiniGen~\cite{lee2024infinigen} reduces KV-cache transfer overhead using attention-related information. These systems exploit model or framework semantics to coordinate computation, data placement, or transfers. In contrast, \sys manages GPU memory residency through transparent demand paging and predicts future migration demands using only UVM-visible runtime information.
\section{Conclusion}
\label{sec:Conclusion}
We present \sys, a UVM-based system that combines high-performance pinned CPU memory with transparent demand paging for LLM inference on CPU--GPU superchips. By reducing software overhead and exploiting spatial and temporal locality, \sys substantially improves migration efficiency and inference performance. Future work will extend \sys to scientific computing workloads with diverse memory-access patterns.

\bibliographystyle{plain}
\bibliography{AIInfra}

\end{document}